# Personalization Without the Person: A Scoping Review of Physical AI in Assistive and Rehabilitative Systems

Melika Barjesteh Vaezi [1], Faraz Gholamzadeh Gharehgheshlaghi [2] and Ahmad Gholizadeh Lonbar [3]

[1] Department of Kinesiology and Sport Management, Texas Tech University, Lubbock, TX, United States

[2] Department of Industrial Engineering, Ankara Yıldırım Beyazıt University, Keçiören, Ankara 06010, Türkiye

[3] Department of Civil, Construction, and Environmental Engineering, University of Alabama, Tuscaloosa, AL, United States

Correspondence: Ahmad Gholizadeh Lonbar, agholizadehlonbar@crimson.ua.edu

*Running title: Personalization without the person*

## Abstract

**Background.** Personalization is the standard justification for machine learning in assistive and rehabilitative robotics, but the word covers two claims: adaptation to a signal the person emits, and adaptation to what the person experiences and wants. To map Physical AI in assistive and rehabilitative systems on a User Involvement Tier (Ignored, Modeled, Engaged) and a Personalization Level (A mechanical to F participatory), and to examine whether methodological sophistication co-occurs with evidence about the person. Scoping review reported according to PRISMA-ScR. Scopus, Web of Science and IEEE Xplore were searched on 7 June 2026. Peer-reviewed reports in English of systems that close a perception, decision and control loop through a body acting on or with a person were eligible. Records were ranked by TF-IDF similarity to a topic statement and screened to rank 110; 86 studies were charted and coded on both axes and on descriptive variables, and associations were examined with risk ratios on the 52 primary studies. Recall below the threshold was estimated by a language-model screen of 150 unscreened records. Of 52 primary studies, 7 were Ignored, 28 Modeled and 17 Engaged. Of 19 real-time adaptive controllers, 14 individualized to the wearer's signal without engaging the wearer, and only 1 measured a subjective outcome. Nine of 86 studies measured anyone's subjective experience, and no worn-device study asked a patient. Only 10 primary studies (19%) evaluated a system on two or more target-population members. Advanced-AI studies recruited patients less often than simpler systems (risk ratio 0.27, 95% CI 0.09 to 0.85) and reached the Engaged tier less often, but both associations were confounded by embodiment: worn devices reached the Engaged tier in 22% of studies against 75% of non-worn systems (0.29, 0.14 to 0.61). The Engaged share of primary studies fell from 44% before 2023 to 22% after (0.51, 0.22 to 1.16). An estimated 85 further eligible studies lie below the screening threshold; all estimates are on a relevance-ranked sample. The field personalizes to the signal rather than to the person. Claims of personalization should state which sense is meant, on whom it was shown, and whether anyone was asked.

# 1. Introduction

## 1.1 Movement impairment and the technologies built to address it

Loss of mobility and upper-limb function is among the most consequential outcomes of stroke, spinal cord injury, cerebral palsy, multiple sclerosis, Parkinson's disease and age-related decline. The Global Burden of Disease study estimates that 2.41 billion people live with a condition that would benefit from rehabilitation, a figure that rose by 63% between 1990 and 2019 (Cieza et al., 2021), and stroke alone remains the second leading cause of death and the third leading cause of disability worldwide (GBD 2021 Stroke Risk Factor Collaborators, 2024). The technological response has been sustained: powered exoskeletons and exosuits, end-effector and body-weight-supported gait trainers, smart walkers, hand and wrist orthoses, wearable biofeedback units, and socially assistive robots that coach, motivate and supervise. Devices from this lineage have reached the clinic, and several have regulatory clearance.

The technology has not, however, been adopted at the rate its technical performance would predict. Abandonment of assistive devices by the people they were prescribed for is a long-documented phenomenon. In the classic survey, 29% of devices were abandoned, and the strongest predictor was that the user's opinion had not been considered in selection (Phillips & Zhao, 1993); two decades later a national health-service survey found the same pattern, with inappropriate design the most common reason given (Federici et al., 2016). When exoskeleton stakeholders are asked what matters, they name fall risk, comfort and cost ahead of any performance metric (Wolff et al., 2014), and a literature review of user perspectives on exoskeletons found almost no published studies that had asked (Hill et al., 2017).

This is the tension the present review addresses. The engineering literature is measured in estimation error and assistive torque; the adoption literature is measured in comfort, trust and fit. If the studies that build the most capable systems are systematically not the studies that ask the person anything, then the field's recommendation that it should become more user-centred is being made without any measurement of how far from user-centred it currently is.

## 1.2 Physical AI: definition and lineage

Artificial intelligence in healthcare is conventionally divided into a virtual branch, comprising algorithms that operate on data, and a physical branch, comprising systems that sense and act in the world through a body. Hamet and Tremblay (2017) drew this distinction for medicine, Londhe and Bhasin (2019) carried it into oncology, and it is from this separation that the term Physical AI has acquired currency; Miriyev and Kovač (2020) define it as the theory and practice of creating physical systems capable of performing tasks associated with intelligent organisms, and Thakur et al. (2025) develop it into a general framework for robotics. The distinction is not peculiar to medicine. Most applied machine learning remains virtual in this sense, whether it segments medical images (Ahmadi, Nia, et al., 2025), detects heat stress in workers from infrared imagery (Gholizadeh Lonbar, Chen, & Song, 2025), forecasts demand and optimizes a supply chain (Budak et al., 2026), calibrates or produces flood inundation maps (Baruah et al., 2025; Nikrou et al., 2025), in a field where rapid mapping supports dam operations (Balachandran et al., 2026) and model predictions are benchmarked against remote-sensing observations and against one another (Cohen et al., 2025; Nikrou et al., 2026), or assesses and manages infrastructure and building energy through segmentation models and digital twins (Ahmadi, Gholizadeh Lonbar, et al., 2025; Kazemi Naeini et al., 2025; Nikpour et al., 2025; Sharifi et al., 2024); it becomes physical when the model is coupled to a body that moves, as in robot- and drone-based building inspection (Gholizadeh Lonbar & Chen, 2025;

Gholizadeh Lonbar, Wen, et al., 2025). The lineage of the physical branch is older: embodied artificial intelligence has argued for three decades that intelligence is constituted through the coupling between a body, its sensors and an environment (Chrisley, 2003; Pfeifer & Bongard, 2007), and contemporary wearable-robotics research has inherited that argument, organizing the field around an embodied perception, interaction and cognition triad (Wu et al., 2026).

For the purposes of this review we adopt an operational definition that is mechanism-based rather than terminological, because the literature uses physical AI, embodied AI and embodied intelligence interchangeably. A system is within scope when a perception, decision and control loop is closed through a physical body that acts on or with a person, or when the work develops models, datasets or simulators explicitly for such a system. This admits a worn exoskeleton, a grounded gait trainer, a socially assistive robot and an offline gait-phase classifier built for exoskeleton control, while excluding purely informational clinical AI, and it makes the boundary auditable: the question is whether a loop closes through a body, not whether the authors used a particular phrase. What has changed in the last decade is the practical stakes. A loop that once ran on a laboratory hexapod now runs on a device strapped to a person's leg, and the environment with which it couples is a human body with its own pathology, variability, preferences and tolerance for discomfort.

## 1.3 Personalization: the field's central claim and its ambiguity

Across wearable robotics, rehabilitation robotics and socially assistive robotics, the dominant justification offered for introducing machine learning is personalization. Fixed trajectories and hand-tuned impedance parameters are said to fit the average user and therefore nobody; learned models are said to adapt the device to the individual. The claim is the organizing premise of much of the primary literature: gait-phase classifiers are personalized (Guerra et al., 2024; Soldi et al., 2025), trajectory generators are personalized (Semwal et al., 2023; Ren et al., 2025), impedance controllers adapt online (Janna et al., 2024; Srisuchinnawong et al., 2024), transfer learning reduces the per-subject calibration burden (Zhao et al., 2025; Tian et al., 2025), and human-in-the-loop optimization searches an assistance parameter space against the wearer's own physiological response (Chen, Ding and Zhang, 2023; Nathella et al., 2025), following the landmark demonstrations of that approach outside the corpus (Zhang et al., 2017; Slade et al., 2022).

The word personalization, however, conceals two separate propositions. The first is that the device is individualized to a signal the person emits: an electromyogram, a joint angle, a plantar-pressure profile, a metabolic cost. The second is that the device is individualized to what the person wants, finds comfortable, trusts or would choose. Both are legitimate senses of the word. They are validated by different kinds of evidence, they fail in different ways, and a literature can be rich in the first while being almost empty of the second. Nothing in the standard vocabulary of the field forces the distinction to be made, and as a consequence a device that has never elicited a single preference judgement from a single wearer can be, and routinely is, described as personalized.

The distinction is not merely semantic. Signal-level and experience-level individualization can point in opposite directions. A controller that minimizes metabolic cost may select an assistance profile the wearer finds unpleasant, and a study that compared the two directly found that wearers' preferred exoskeleton settings were unrelated to the anthropometric variables commonly used to tune them (Ingraham et al., 2022). A wearer who does not trust a device will not wear it, at which point its measured efficiency is irrelevant.

## 1.4 What existing reviews cover, and the structural blind spot

The secondary literature in this space is substantial. Reviews catalogue sensing modalities (Zhang et al., 2025; Li et al., 2024), taxonomize control architectures from finite-state machines to deep reinforcement learning (Rakhmatillaev et al., 2026; Pang et al., 2026; Tucker et al., 2015), summarize clinical evidence by diagnosis (Cha et al., 2025), map embodied-intelligence frameworks onto perception, interaction and cognition (Wu et al., 2026), survey assisted mobility across device classes (Gao et al., 2025), and review measurement and control in gait-training systems (Han et al., 2022). Several are formal systematic reviews (Vélez-Guerrero et al., 2021; Yao et al., 2026).

What they have in common is that their unit of analysis is the technology. This produces a structural blind spot. Surveyed along the axis of methodological sophistication, the field shows rapid and genuine progress. Surveyed along the axis of whether anyone measured how the technology felt to the person using it, a different picture may emerge, but no technology-centred review is constructed so as to make that second picture visible, because none codes for it. The benchmarking literature has noticed the asymmetry from the inside: a systematic review of exoskeleton evaluation found a clear bias toward generic kinematic and kinetic indicators despite the availability of human–robot interaction metrics (Pinto-Fernandez et al., 2020), and a survey of 191 exoskeleton developers found that most involve users but often with methods not based on validated measures (Ármannsdóttir et al., 2020). Outside rehabilitation, the needs of the people a system is meant to serve have been elicited before an AI-assisted platform was designed, for example in a community-engaged study of home weatherization (Chen, K., et al., 2026). The near-universal closing recommendation of the reviews is that the field should move toward user-centred design, a recommendation repeated without being converted into a measurement of the distance still to travel. A second, related gap concerns validation: reviews report what systems can do, typically as accuracy, root-mean-square error or reduction in metabolic cost, but rarely report in a systematic way who those results were obtained on.

## 1.5 A two-axis framework and the review's questions

This review was designed to close both gaps by changing the unit of comparison. Rather than classifying studies by what their systems are made of, we classify every record on two questions. The User Involvement Tier asks whether a real human is in the loop at all and, if so, whether that human's subjective experience was measured or that human held authority over the system; it has three ordered levels, Ignored, Modeled and Engaged. The Personalization Level asks by what mechanism the system is tailored to an individual; it is a nominal set of seven categories, from mechanical adjustment through static anthropometric fitting, transfer learning, real-time adaptation and human-in-the-loop optimization to participatory design and acceptance measurement, plus a category for studies that describe no mechanism.

The axes are not independent by construction: two of the mechanism categories (human-in-the-loop optimization and participatory or acceptance methods) satisfy the Engaged definition, so some cells of the cross-tabulation are empty or full by definition. The informative region of the table is the one where the definitions are silent about the person, namely the static, transfer-learning and real-time adaptive mechanisms, and it is there that the review's principal question is answered: does the capability to adapt a device to an individual co-occur with evidence about that individual, or are the two distributed across different studies? To our knowledge no previous review of this literature has coded and cross-tabulated these two properties. Both axes are supplemented by an ordinal evidence class recording how far each study travelled from concept to human deployment, and by charted variables for device class, body region, AI method family, sensing modality, sample size and validated population.

The review addresses four questions. RQ1: What is the extent, distribution and maturity of the evidence base for Physical AI in assistive and rehabilitative systems? RQ2: On whom have these systems been validated, and with what sample sizes? RQ3: How are studies distributed across the User Involvement Tier and Personalization Level, and what does their cross-tabulation reveal? RQ4: Is methodological sophistication associated with, independent of, or inversely related to evidence of user involvement and target-population validation? We report the review as a scoping review because the corpus is methodologically heterogeneous by design, includes non-interventional and conceptual work, and its purpose is to map the shape and gaps of a field rather than to pool effect estimates.

# 2. Methods

## 2.1 Protocol, reporting standard and review type

The review follows the Preferred Reporting Items for Systematic Reviews and Meta-Analyses extension for Scoping Reviews, PRISMA-ScR (Tricco et al., 2018), and the Joanna Briggs Institute methodological guidance for scoping reviews (Peters et al., 2020), which build on the framework of Arksey and O'Malley (2005); the completed checklist is Supplementary Table S11. A scoping design was selected over an effectiveness review for three reasons. First, the research question concerns the distribution and characteristics of a research literature, not the magnitude of a treatment effect. Second, the eligible literature spans device engineering, offline machine learning, simulation, qualitative interview studies and acceptance surveys, so no single outcome is measured across enough studies to pool. Third, a defining feature of the corpus, that most studies report no patient-relevant outcome at all, is itself a finding, and an effectiveness review would exclude precisely the studies that make that finding visible. Consistent with PRISMA-ScR, no formal risk-of-bias appraisal of individual studies was performed; instead an explicit evidence-class variable was charted for every record (Section 2.6) so that the maturity of the evidence can be reported directly. The review was not prospectively registered and no protocol was published; this is stated as a deviation from best practice rather than presented as a methodological choice.

## 2.2 Eligibility criteria

Eligibility was framed using the Population, Concept and Context structure recommended for scoping reviews (Supplementary Table S1). The population comprised people receiving physical assistance, rehabilitation or care, of any age and with any condition affecting movement or function; unimpaired participants were eligible where the stated target was a clinical population, and clinicians and caregivers where they were the users of the system. The concept was Physical AI as defined in Section 1.2: systems in which a perception, decision and control loop is closed through a physical body that acts on or with a person, or models, datasets and simulators explicitly developed for such a system. Purely virtual clinical AI with no physical embodiment and no stated physical-system target was excluded. Any setting and any study design were eligible, including reviews, position papers, and qualitative studies of users' experience of or perspectives on such systems. Peer-reviewed journal articles, full conference papers and preprints of completed work in English were eligible, with no date restriction; abstracts, posters, editorials, book chapters, patents, theses and non-English reports were not. Short and late-breaking conference papers that report original data were treated as full conference papers; three such reports are included (Jung et al., 2011; Casas et al., 2018; Seaborn et al., 2021).

Because one objective is to situate assistive Physical AI within the wider embodied-AI literature, a deliberately permissive concept criterion was applied at screening and the domain boundary was then enforced analytically at the charting stage through the domain and evidence-class variables rather than by exclusion. Records addressing embodied or physical AI outside the assistive and rehabilitative domain were retained as an explicit contrast set, are reported separately throughout, and are never included in primary counts. One qualitative study of lived recovery after stroke with no device (Arntzen et al., 2015) does not meet the concept criterion as written. It was retained as a deliberate exception because it is the only record in the search output that reports patients' own account of recovery, and it is counted in the primary set; every count that depends on it is reported with and without it in Supplementary Table S14, and its exclusion changes no conclusion.

### 2.3 Information sources and search strategy

Three bibliographic databases were searched on 7 June 2026: Scopus, Web of Science Core Collection and the IEEE Xplore Digital Library. The three were selected to cover, respectively, the multidisciplinary biomedical and engineering literature, the indexed journal literature with citation data, and the engineering and robotics conference literature, which carries a large share of primary work in this field and is poorly indexed elsewhere. No date limits were imposed; the search returned records from 2003 onward. A single Boolean strategy was applied across all three sources without modification other than that required by each interface's syntax. The concept block combined the vocabulary of physical and embodied intelligence; the context block combined clinical, rehabilitative and movement-related terms:

```
ALL ( ( "physical AI" OR "embodied AI" OR "embodied intelligence" OR "embodied agent" OR
"embodied artificial intelligence" ) AND ( health* OR rehab* OR therap* OR assist* OR
clinical OR patient OR disab* OR mobility OR gait OR locomotion OR exoskeleton OR prosthe*
OR wearable OR "human movement" OR "motor" ) )
```

The string was entered as an all-fields search in each interface (ALL in Scopus, ALL= in the Web of Science Core Collection advanced search, and All Metadata in IEEE Xplore), with the truncation and phrase operators shown; no other limits were applied (Supplementary Table S2).

The strategy was supplemented by citation chasing of the reference lists of included reviews and of the most frequently cited primary studies, which added one report (Section 2.4). Scopus returned 770 records, Web of Science 541 and IEEE Xplore 329, a total of 1,640; normalized-title deduplication of the pooled export left 1,088 unique records, each credited to the first source in which it was retained, in the order Web of Science, Scopus, IEEE Xplore (Supplementary Table S2; Figure 2a). Overlap between Scopus and Web of Science was substantial, whereas IEEE Xplore contributed an almost entirely non-overlapping conference literature.

### 2.4 Selection process

Because the concept vocabulary of this field is unusually diffuse (embodied intelligence returns ophthalmology, autonomous driving, extended-reality workplaces and swarm robotics alongside rehabilitation exoskeletons), conventional sequential title-and-abstract screening of the full set would have been dominated by records with no plausible relevance. A screening-prioritization procedure based on lexical similarity was therefore applied. Each unique record's title and abstract, and a short natural-language statement of the review topic, were represented as term-frequency–inverse-document-frequency (TF-IDF) vectors, and records were ranked by the cosine similarity between each record and the statement. Ranking records by predicted relevance and screening in that order is an established use of text mining in systematic reviews (O'Mara-Eves et al., 2015; van de Schoot et al., 2021); those methods, however, update the ranking iteratively as screening proceeds and stop on a run of irrelevant records, whereas the procedure used here was a single static ranking of which the top 110 records were screened by one reviewer. The stopping point of 110 was set in advance by the full-text screening and charting capacity of a single reviewer within the project period, and was not determined by the yield, which remained high up to rank 100 (Section 3.1). The similarity score at the threshold was 0.104 against 0.239 at rank 1 (Figure 2b). The 978 records below the threshold were not screened. All 110 screened records were sought for retrieval; none was excluded on title and abstract alone.

Of the 110 reports sought for retrieval, 9 were not retrieved: 5 were not research reports (two catalogue records of a seminar volume and three conference-proceedings front-matter records) and 4 could not be obtained in full text at the time of screening; the abstracts of the latter are considered in Section 5.1. The remaining 101 were assessed in full text. Sixteen were excluded: 15 did not meet the eligibility criteria, and 1 was a second indexing of a report that had already been included, the same conference paper having been retrieved from Web of Science and Scopus under differently formatted titles that normalized-title deduplication had not merged. The remaining 85 reports were included, and citation chasing of the reference lists of the included reviews and of the most frequently cited primary studies added 1 further report (Chrisley, 2003), giving 86 unique studies for synthesis. The duplicate record is retained in the charting sheet for traceability and is counted once in all analyses. Figure 1 presents the PRISMA-ScR flow. Reasons for exclusion at full text were not logged contemporaneously; they were reconstructed retrospectively by re-applying the eligibility criteria to the titles and abstracts of the non-included records and are reported, with that caveat, in Supplementary Table S3. The direction of selection bias introduced by the prioritization is discussed in Section 5.1: because the ranking rewards lexical overlap with the topic statement, records whose abstracts share its vocabulary of assistance, rehabilitation, patients and users are expected to rank higher, so the Engaged share reported here is more likely to be an overestimate than an underestimate of the share in the full set.

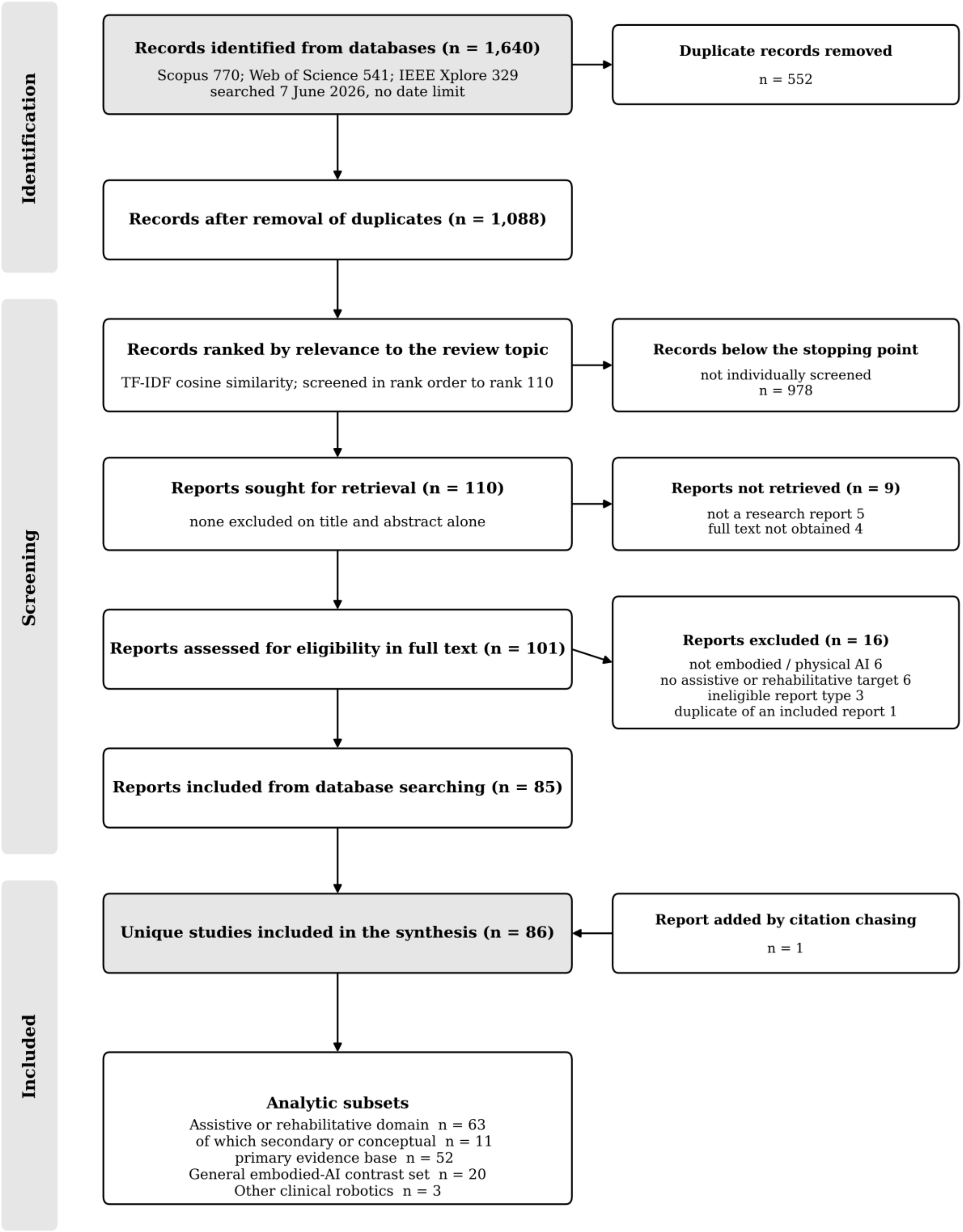

**Figure 1. PRISMA-ScR flow of information through the review. The relevance-ranking step replaces conventional sequential title-and-abstract screening; the 978 records below the stopping threshold were ranked but not individually assessed. Reasons for exclusion at full text were reconstructed retrospectively (Supplementary Table S3).**

## 2.5 Data charting

A charting form was developed iteratively by one author against the first ten included reports and then applied to the full set. Fourteen fields were extracted verbatim or near-verbatim from each report: authorship and year; title; venue; research method, including design, sample composition, protocol and ethical approval; AI or machine-learning model, including architecture, training regime and hyperparameters where reported; sensors and hardware; application domain and target condition; key findings; performance metrics; principal contribution; reported limitations; a free-text assessment of relevance to user-centred design; extraction notes; and a field for a second reader's comments on the extraction. Charting was performed by one reviewer and read in full by a second author, whose comments were resolved by discussion. Where a report described several experiment blocks, each was charted separately within the research-method field so that sample sizes could be attributed to the correct validation stage. One charted record was extracted from two reports by the same authors on a single continuous programme of work and is cited by the first (Rajasekaran et al., 2016); it is treated throughout as one study.

## 2.6 Analytic coding framework

Charted records were coded on two classification axes and on a set of descriptive variables. The axes were constructed inductively from the charted data rather than adopted from an existing framework, which means that the categories and the tests reported in Section 3.9 were developed on the same data; this is acknowledged as a limitation in Section 5.1. The first axis asks what the study did with the human; the second asks what mechanism the system uses to fit an individual. The two axes were coded in separate passes over the corpus so that knowing a study's mechanism did not influence the judgement about its user involvement. Table 1 gives the definitions and the discriminating test applied for each category, including the operational rules that resolved the boundary cases encountered during coding. Levels are mutually exclusive; where a study had both an adaptive mechanism and acceptance measurement, the mechanism was coded as the level and the measurement was captured by the tier and its sub-code. This arose once: Lee et al. (2024) measured preference alongside an adaptive controller and was coded Level D and Engaged; had the measurement been given priority the study would have been Level F and the Level D row of Table 4 would read 2, 14 and 2.

Two features of the framework should be stated at the outset because they shape what the cross-tabulation can and cannot show. First, the axes are partially nested by construction. The Engaged definition includes human-in-the-loop optimization against the person's own response and participatory or acceptance methods, so every study at Level E or F is Engaged by definition, and the cells Ignored or Modeled by E or F are empty for that reason. Conversely, no study at Level A, B or C reached the Engaged tier, but nothing in the definitions required that. The informative region of the table is therefore Levels B, C and D against Modeled and Engaged, and the principal finding is stated on Level D. Second, Level E is coded Engaged because the optimizer's objective is defined on the person, not because the person's experience was measured; in the three Level E studies in this corpus the objective was a physiological or performance proxy. To make this visible, every Engaged study was additionally sub-coded by the form its engagement took: subjective experience measured (and, if so, from whom and with what kind of instrument), user or therapist authority over system behaviour without measurement, human-in-the-loop optimization against a proxy, or secondary and conceptual work. The Engaged tier is thus a minimal criterion, necessary but not sufficient for user-centred evaluation, and is reported as such.

**Table 1. The two classification axes: definitions, discriminating tests and operational rules.**

| Axis and category | Definition | Discriminating test and operational rule |
| --- | --- | --- |
| **User Involvement Tier (ordered)** | | |
| Ignored | No signal from an identifiable human individualizes the system. The work is mechanical, simulated, bench-tested or conceptual; where human data appear at all they serve as a single or population-average reference trial for offline training | Does any signal from an identifiable human participant individualize the system? No. Rule: simulations driven by one reference trial or an averaged dataset are Ignored |
| Modeled | The individual's own physiological, kinematic or behavioural signal individualizes the system, but no measure of the individual's subjective experience is taken and the individual holds no authority over system behaviour. The human is a source of signal, not a respondent | Does a signal from an identifiable human individualize the system? Yes. Was experience measured or authority held? No. Rule: offline individualization on recorded signals from two or more identifiable participants counts as Modeled whether or not the participants were present in the study; reviews that synthesize such systems are Modeled |
| Engaged | The person's subjective experience or direct authority shapes system behaviour: comfort, trust, preference, usability or acceptance measurement; participatory or co-design; therapist-in-the-loop customization; human-in-the-loop optimization against the person's own response; or user control over the device | Was subjective experience measured, or did the user or therapist hold authority over system behaviour, or was an optimizer driven by the person's own response? Yes. Rule: Engaged studies are sub-coded as measured (patient, unimpaired user or clinician respondent; validated, ad hoc or qualitative instrument), authority only, human-in-the-loop against a proxy, or secondary and conceptual |
| **Personalization Level (nominal)** | | |
| A Mechanical | Adjustable geometry, anthropometric scaling, custom fitting or additive manufacture. No adaptive algorithm of any kind | Is the only individualization a physical adjustment made before use? |
| B Static / anthropometric | Parameters fixed offline from personal attributes (height, mass, segment length, self-selected speed). No feedback loop after fitting | Are parameters set once from personal attributes with no subsequent update? |
| C Transfer learning | A model is transferred or fine-tuned to a new user or population; typically framed as a user-dependent versus user-independent comparison | Is cross-subject or cross-population generalization the explicit mechanism? |
| D Real-time adaptation / RL | The controller updates online from the wearer's own signal, with no human intervention in the optimization | Does the controller change its behaviour during use from the signal of the wearer or of a simulated wearer? Rule: adaptation to terrain alone, with no wearer-specific update, is N/A |
| E Human-in-the-loop optimization | An explicit optimizer (e.g. CMA-ES, Bayesian optimization) minimizes an objective function defined on the wearer's own performance or physiological response | Is an explicit optimizer driven by a measured response of this wearer? Note: satisfies the Engaged definition by construction |
| F Participatory / acceptance | Comfort, trust, acceptance, usability or preference is directly measured, or a therapist or patient actively shapes system behaviour | Is the person's judgement or authority itself the mechanism? Note: satisfies the Engaged definition by construction |
| N/A | No discrete personalization mechanism is described: reviews, conceptual work, | None of the above applies |
| | classification-only sensing, and systems with no individualization | |

Every study was additionally coded on publication year; venue type; country of the first author's first-listed affiliation; domain (assistive or rehabilitative, general embodied AI, other clinical); device class; body region; AI method family; sensing modalities (multi-label); number of unimpaired and target-population participants; and validated population. An ordinal evidence class captured how far each study had progressed from concept to human deployment: E0, secondary or conceptual; E1, simulation only or offline modelling on a secondary dataset; E2, bench or technical validation with no human participants beyond a single demonstrator; E3, human-subject study with unimpaired participants only; E4, human-subject study including one or more participants from the target population (Supplementary Table S4). Device class and body region were coded from what the study actually operated, not from declared hardware capability; AI method family was coded from the component responsible for individualization, with rule-based and model-based control coded explicitly as no learned model rather than left blank; and participant counts record only people who interacted with or were measured by the system in that study, excluding participants contributing to secondary datasets.

## 2.7 Synthesis and statistical analysis

Synthesis is descriptive and quantitative. Frequencies and percentages are reported for all categorical variables, and because the review reports counts against three denominators the denominator is stated in every case: the full charted set ($n = 86$ unique studies), the assistive and rehabilitative subset ($n = 63$), and the primary evidence base, defined as assistive and rehabilitative studies that are not secondary or conceptual literature ($n = 52$). The convention adopted throughout is that distributions on the two classification axes are reported on both the full set and the primary set, whereas every claim about validation, sample size or the association between method and involvement is made on the primary set only, since reviews and out-of-domain work cannot recruit a patient. Sample sizes are summarized as medians and ranges and are reported separately for unimpaired and target-population participants.

Two associations were planned at the design stage, corresponding to RQ4: AI method sophistication against target-population validation, and AI method sophistication against User Involvement Tier. For these, advanced AI comprises deep supervised learning, deep reinforcement learning, generative models and black-box optimization; all other categories, including rule-based and model-based control, classical machine learning and two qualitative studies with no model, are treated as non-advanced. Two further analyses were added after the data had been examined and are labelled post hoc wherever they appear: device embodiment (worn versus non-worn physical system) against involvement and validation, and the sophistication contrasts repeated within each embodiment stratum, because embodiment and method family proved not to be independent. Associations are reported as risk ratios with 95% confidence intervals (log method, with a continuity correction of 0.5 where a cell is zero) and Fisher's exact test (two-sided), expected cell counts being small throughout. Temporal comparisons contrast the most recent period (2023 to June 2026; 2026 is a half year) with all earlier work, and the four reporting periods were chosen so that no early period had fewer than nine studies; the Engaged share in the most recent period is also standardized to the embodiment composition of the earlier period and vice versa. Given the exploratory framing of a scoping review, p-values are reported without multiplicity adjustment and are interpreted as descriptive rather than confirmatory. Analyses were performed in Python 3.11 with SciPy 1.11; the analysis script reproduces every count, table and figure from the coded dataset.

### 2.8 Reliability of coding

Screening, charting and primary coding of both axes were performed by one reviewer, and the charting was read in full by a second author. To estimate the reproducibility of the two classification schemes, a random sample of 17 studies (20% of the corpus; random seed recorded in the analysis script) was independently re-coded by a second coder blind to the primary codes, the cross-tabulation and the manuscript. The planned independent human second coding could not be completed within the project period; the second coder was therefore a large language model (Claude Fable 5.1, Anthropic; accessed 23 October 2026; single run), used in a fresh session with no access to the manuscript, the analysis outputs or any earlier interaction. It was instructed with the category definitions and discriminating tests of Table 1 and given, for each sampled study, the title, authors and year and eight charted fields (research method, AI or machine-learning model, sensors, application domain, key findings, performance metrics, principal contribution and reported limitations); the free-text relevance assessment, the extraction notes and the second reader's comments were withheld. It returned a tier, a level and a one-sentence rationale for each study, which were scored without editing (Supplementary Table S5). The verbatim instructions and outputs are supplied with the data. Because the second coder worked from the charted fields, the resulting agreement measures the reproducibility of the coding step conditional on the extraction, not of the whole pipeline; and because the coder was not a member of the field, agreement indicates that the definitions can be applied consistently to the charted text, not that two experts would agree (Section 5.1). Agreement was quantified with Cohen's kappa with bootstrap 95% confidence intervals. The primary coder's codes were retained for all analyses; the cases of disagreement are reported individually in Supplementary Table S5, and the sensitivity of the principal findings to the second coder's tier assignments is reported in Section 3.9. The same model, in a separate fresh session instructed with the eligibility criteria of Section 2.2 and Supplementary Table S1, performed the title-and-abstract screen of the 150-record recall sample described in Section 3.1; the records it classed as eligible or undecidable are listed in Supplementary Table S13 so that they can be verified.

## 3. Results

### 3.1 Study selection

The three database searches returned 1,640 records. Removal of 552 duplicates left 1,088 unique records, which were ranked by lexical relevance to the review topic. Screening in rank order was stopped at 110 records; 9 were not retrieved, 101 were assessed in full text, 16 were excluded (15 ineligible and 1 duplicate indexing of an included report) and 85 were included. Citation chasing added 1 further report, giving 86 unique studies for synthesis (Figure 1).

Figure 2 characterizes the search output. Web of Science was credited with the largest number of unique records (434; 39.9%), with Scopus and IEEE Xplore credited with 326 (30.0%) and 328 (30.1%) respectively under the crediting order stated in Section 2.3 (Figure 2a). IEEE Xplore records were almost never merged with Scopus or Web of Science records (328 of 329 retained). Because normalized-title matching is sensitive to formatting, this probably reflects residual duplication as well as genuine non-overlap, so the unique-record count should be read as an upper bound; even so, omitting the engineering conference literature would have removed a large share of the retrievable records. All 85 database-derived studies were matched to titles in the top 110 of the ranked list; they occupy 86 ranked positions because one study was indexed twice. Of those 86 positions, 63 were credited to Web of Science, 16 to IEEE

Xplore and 7 to Scopus. The 86th unique study, Chrisley (2003), entered by citation chasing and is not in the ranked list. The relevance-ranking profile (Figure 2b) shows a decay from 0.239 at rank 1 to 0.104 at rank 110 and a long, flat tail thereafter. The yield of included records did not fall until the last ten ranks: by decile of rank, 6, 8, 7, 9, 10, 9, 9, 7, 8 and 9 of each ten records at ranks 1 to 100 were included (the duplicate indexing counted as included), and 4 of the ten at ranks 101 to 110; the last included record sat at rank 110 (Supplementary Table S2b).

Because the inclusion rate was still high at rank 100, recall below the threshold was estimated directly. A random sample of 150 of the 978 unscreened records was screened on title and abstract against the eligibility criteria by the language-model screener described in Section 2.8: 13 (8.7%; 95% Wilson CI 5.1% to 14.3%) would enter the assistive and rehabilitative set, 71 would enter the contrast set, 6 could not be decided without full text (two of them probably not in English and so ineligible) and 60 were ineligible (Supplementary Table S13). Extrapolated to the 978 unscreened records, roughly 85 eligible assistive or rehabilitative studies (interval 50 to 140, excluding the undecidable records; about 110, 70 to 170, if the four undecidable records that could be in English were also eligible) remain below the threshold, a number comparable to the 63 assistive-domain studies included, and the 71 contrast-set records extrapolate to roughly 460 unscreened general embodied-AI and other-clinical records. Proportions computed on the full corpus are therefore properties of the screened sample, not of the literature, and the primary-study proportions are the ones reported first throughout. The corpus analysed here is therefore a high-precision sample of the literature retrieved by the search rather than a census of it, and all prevalence estimates below should be read as estimates on that sample (Section 5.1).

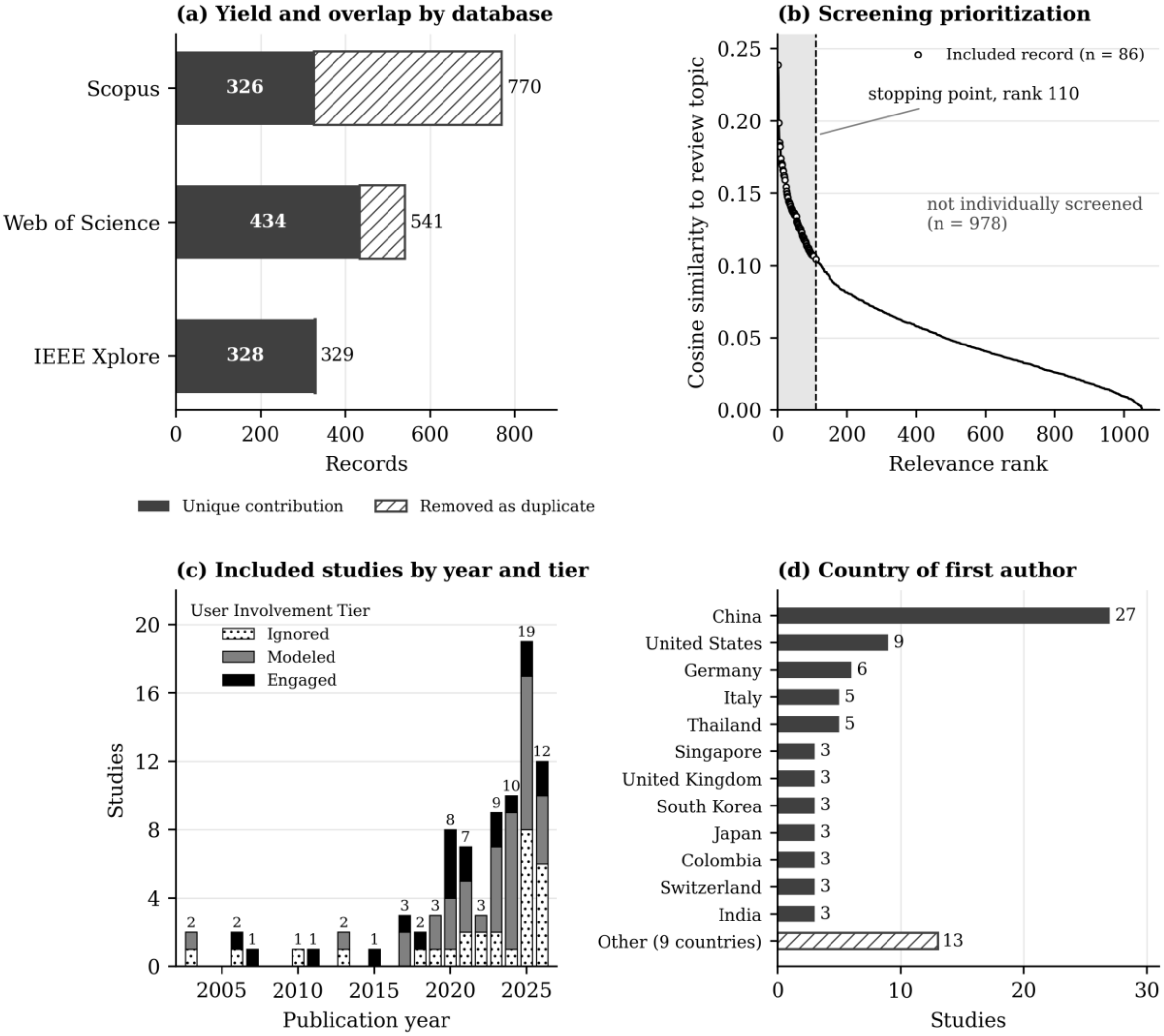

**Figure 2. Search yield, screening prioritization and profile of the included corpus. (a) Records retrieved from each database, partitioned into the unique contribution retained after deduplication and the portion removed as duplicated elsewhere. (b) Cosine similarity of each of the 1,088 unique records to the statement of the review topic, plotted against relevance rank; the shaded region is the screened set (ranks 1 to 110) and open circles mark the records subsequently included. (c) Included studies by publication year, stacked by User Involvement Tier. (d) Country of the first author's first-listed affiliation.**

## 3.2 Characteristics of the corpus

Table 2 summarizes the 86 included studies; per-study characteristics are given in Supplementary Table S6. Publication activity is heavily concentrated in recent years (Figure 2c): 50 of 86 studies (58.1%) were published between 2023 and June 2026, and 31 (36.0%) in 2025 and 2026 alone, against 9 studies (10.5%) in the twelve years to 2014. Journal articles predominate (52; 60.5%) but the conference literature is substantial (33; 38.4%). Authorship is geographically concentrated (Figure 2d): China accounts for 27 studies (31.4%), followed by the United States (9; 10.5%), Germany (6; 7.0%), and Italy and Thailand (5 each; 5.8%); 21 countries are represented in total.

Of the 86 studies, 63 (73.3%) address the assistive and rehabilitative domain, 20 (23.3%) are general embodied-AI work retained as a contrast set, and 3 (3.5%) address other clinical robotics, principally surgical and endovascular intervention. Twenty-four studies are secondary or conceptual (evidence class E0): 11 within the assistive domain and 13 in the contrast and other-clinical sets. The primary evidence base for this review is therefore 52 studies (63 minus 11), and this is the denominator used wherever the text refers to primary studies.

**Table 2. Characteristics of the 86 included studies.**

| Characteristic | n | % |
| --- | --- | --- |
| Publication period | | |
| 2003–2014 | 9 | 10.5 |
| 2015–2019 | 9 | 10.5 |
| 2020–2022 | 18 | 20.9 |
| 2023–2026 (to June 2026) | 50 | 58.1 |
| Venue type | | |
| Journal article | 52 | 60.5 |
| Conference paper | 33 | 38.4 |
| Preprint | 1 | 1.2 |
| Country of first author (top 5 of 21) | | |
| China | 27 | 31.4 |
| United States | 9 | 10.5 |
| Germany | 6 | 7.0 |
| Italy | 5 | 5.8 |
| Thailand | 5 | 5.8 |
| Domain | | |
| Assistive / rehabilitative | 63 | 73.3 |
| of which primary (not secondary or conceptual) | 52 | 60.5 |
| General embodied AI (contrast set) | 20 | 23.3 |
| Other clinical robotics | 3 | 3.5 |
| Evidence class | | |
| E0 Secondary or conceptual | 24 | 27.9 |
| E1 Simulation or offline dataset only | 15 | 17.4 |
| E2 Bench / technical validation only | 6 | 7.0 |
| E3 Human subjects, unimpaired only | 26 | 30.2 |
| E4 Human subjects, incl. target population | 15 | 17.4 |
| Device embodiment (52 primary studies) | | |
| Worn on the body | 32 | 61.5 |
| Non-worn physical system | 12 | 23.1 |
| No physical system (algorithmic or qualitative) | 8 | 15.4 |
| AI method family (52 primary studies) | | |
| No learned model (rule- or model-based control) | 17 | 32.7 |
| Deep supervised learning | 18 | 34.6 |
| Classical machine learning | 6 | 11.5 |
| Deep reinforcement learning | 4 | 7.7 |
| Bio-inspired neural control | 2 | 3.8 |
| Black-box optimization | 2 | 3.8 |
| Generative model | 1 | 1.9 |
| Qualitative study, no model | 2 | 3.8 |

Note. Percentages are of the stated denominator. The two qualitative studies are the interview studies of Arntzen et al. (2015), with no device, and Sørensen et al. (2025), on a home assistive robot.

### 3.3 Systems, body regions and sensing

Worn devices dominate the primary evidence base: of the 52 primary studies, 32 (61.5%) involve a body-worn system, 12 (23.1%) a non-worn physical system (six socially assistive robots, four grounded gait trainers, one mobility platform and one collaborative manipulator) and 8 (15.4%) no physical system, being offline algorithmic work or, in one case, a qualitative study. Within the worn category, lower-limb systems predominate: 14 multi-joint and 12 single-joint systems, three sensing-only wearables, two proximal upper-limb systems and a single hand-and-wrist device. Across the whole corpus, 46 of 86 studies (53.5%) concern the lower limb and 8 (9.3%) the upper limb; the hand and wrist are represented by exactly one study (Supplementary Table S7).

Sensing is dominated by mechanical proprioception rather than physiology (Supplementary Table S8). Joint encoders or potentiometers appear in 27 studies and inertial measurement units in 22, whereas surface electromyography, the modality most closely associated in the field's own discourse with reading user intent, appears in 11, and electroencephalography in a single study. Optical motion capture appears in 11 studies, in most cases as a laboratory ground truth for a model intended to run on inertial or encoder data.

### 3.4 AI method families

Across the 86 studies, 24 are secondary or conceptual, 21 of which (24.4%) survey multiple method families, and 22 (25.6%) implement no learned model at all: 20 rely on rule-based or model-based control and two qualitative studies describe no model. Among studies that do learn, deep supervised learning is the largest family (18; 20.9%), followed by deep reinforcement learning (9; 10.5%), classical machine learning (8; 9.3%), bio-inspired neural control (4; 4.7%), and generative models and black-box optimization (2 each; 2.3%).

Restricting to the 52 primary studies changes the picture (Table 2): deep supervised learning (18; 34.6%) is matched almost exactly by rule- or model-based control with no learned model (17; 32.7%), and two further primary studies are qualitative and describe no model. More than a third of the primary evidence base for AI-powered assistive systems (19 of 52; 36.5%) therefore contains no trained model. Deep reinforcement learning accounts for 4 primary studies (7.7%); of the 9 reinforcement-learning studies in the whole corpus, 6 never leave simulation and a seventh reaches only bench validation on a non-assistive robot.

### 3.5 Populations and validation

Table 3 reports validated population against evidence class for the 52 primary studies. Twenty-seven studies (51.9%) were validated exclusively on unimpaired participants; a further 10 (19.2%) involved no human validation at all, being confined to simulation, offline analysis of a secondary dataset or bench testing. Fifteen studies (28.8%) included at least one participant from the target population, but three were single-case reports and a fourth added one patient to a group of unimpaired participants, so 10 of 52 primary studies (19.2%) evaluated a system on two or more members of the population it was designed for; an eleventh (Arntzen et al., 2015) interviewed nine stroke survivors and involved no device.

Sample sizes are small. Across the 15 primary studies that recruited any target-population participant, the median sample was 5 patients (range 1 to 45; 124 participants in total). Across the 32 studies validated on unimpaired participants, 31 reported a sample size; the median was 5 (range 1 to 26; 212 in total), and one study (Wang, Y., et al., 2026) did not report how many wearers were tested. The single largest target-population sample in the corpus (n = 45) comes from a robot-aided assessment paper published in 2006 (Riener et al., 2006), and the second largest (n = 20) from a socially assistive gait-coach deployment in 2020 (Trinh et al., 2020). Among the included studies, no worn, actuated device was evaluated on more than 6 patients; one record that could not be retrieved bears on this count and is discussed in Section 5.1.

**Table 3. Validated population by evidence class (52 primary assistive and rehabilitative studies).**

| Evidence class | No human validation | Unimpaired only | Single case | Mixed | Target population | Total |
| --- | --- | --- | --- | --- | --- | --- |
| E1 Simulation / offline dataset | 9 | 0 | 0 | 0 | 0 | 9 |
| E2 Bench / technical only | 1 | 1 | 0 | 0 | 0 | 2 |
| E3 Unimpaired participants | 0 | 26 | 0 | 0 | 0 | 26 |
| E4 Incl. target population | 0 | 0 | 3 | 5 | 7 | 15 |
| Total | 10 | 27 | 3 | 5 | 7 | 52 |
| % of 52 | 19.2 | 51.9 | 5.8 | 9.6 | 13.5 | 100 |

Note. Single case = exactly one patient. Mixed = patients and unimpaired participants both tested. Target population = two or more patients and no unimpaired arm.

## 3.6 User Involvement Tier

Of the 86 unique studies, 28 (32.6%) were coded Ignored, 39 (45.3%) Modeled and 19 (22.1%) Engaged. Within the 52 primary studies the distribution is 7 Ignored (13.5%), 28 Modeled (53.8%) and 17 Engaged (32.7%), because much of the Ignored tier consists of reviews and out-of-domain embodied-AI work. The Modeled tier is the single largest category on either denominator. In these 28 primary studies a real person's electromyogram, joint kinematics, plantar pressure or movement history individualizes the system's behaviour, and at no point is that person asked, or measured, for any judgement about the result. In 22 of the 28 the participants were present in the study; in the other 6 the individualization was performed offline on recorded signals from identifiable participants, so that the study involved no human validation of the system (Supplementary Table S9). Nineteen of the 28 are worn devices and 17 use an advanced AI method. Of the 7 Ignored primary studies, 4 involved no human participant and 3 recorded participants whose data did not individualize the system.

Tier is related to evidence class (Supplementary Table S9). Every one of the 15 primary studies that recruited target-population participants sits in the Modeled or Engaged tier, and 10 of the 15 (66.7%) are Engaged, against 32.7% of primary studies overall. Conversely, all 15 simulation-only and offline-dataset studies in the corpus are Ignored or Modeled; not one is Engaged.

The Engaged tier is heterogeneous, and the sub-coding described in Section 2.6 shows how heterogeneous (Supplementary Table S12). Of the 19 Engaged studies, 9 measured somebody's subjective experience: 5 asked patients or target users (Trinh et al., 2020; Raigoso et al., 2021; Casas et al., 2018; Sørensen et al., 2025; Arntzen et al., 2015), 3 asked unimpaired wearers (Otálora et al., 2023; Pinheiro et al., 2020; Lee et al., 2024), and 1 asked clinicians only (Seo et al., 2020). Four of the nine used a validated instrument (the Quebec User Evaluation of Satisfaction with assistive Technology, the System Usability Scale or the Almere acceptance model), two used qualitative interviews and three used an ad hoc rating. A further 5 Engaged studies gave the user or therapist authority over the system's behaviour without measuring any subjective outcome, 3 optimized against a physiological or performance proxy, and 2 are conceptual or secondary. On the whole corpus, therefore, 9 of 86 studies (10.5%) measured anyone's experience, and 5 (5.8%) measured a patient's. Among the 32 worn-device studies, 3 measured a wearer's experience, in every case an unimpaired wearer's; no worn-device study in the corpus asked a patient.

## 3.7 Personalization Level

Thirty-eight of the 86 studies (44.2%) describe no discrete personalization mechanism and are coded N/A; these are predominantly reviews, conceptual work and out-of-domain robotics. Among the 48 studies that do describe a mechanism, real-time adaptation (Level D) is by a wide margin the most common, with 19 studies (39.6% of mechanism-bearing studies), followed by participatory design and acceptance (Level F, 10; 20.8%), transfer learning (Level C, 9; 18.8%), static or anthropometric fitting (Level B, 5; 10.4%), human-in-the-loop optimization (Level E, 3; 6.3%) and purely mechanical adjustment (Level A, 2; 4.2%). The two adaptive levels, D and E, together account for 22 studies, more than twice the number at Level F; 31 of the 48 mechanism-bearing studies (64.6%) use a learned or adaptive mechanism (Levels C, D or E).

## 3.8 Cross-tabulation of the two axes

Table 4 and Figure 3 present the cross-tabulation. Three features are visible, and the first is the review's principal finding.

First, Level D, the one mechanism category on which the definitions are silent about the person and which is populated enough to compare, splits 2, 14 and 3 across Ignored, Modeled and Engaged. The 14 Modeled studies are systems whose controllers continuously adapt to the wearer's own real-time signal and in which no measure of the wearer's experience was taken; the 2 Ignored studies are pure simulations; the 3 Engaged studies are described below. A real-time adaptive controller in this corpus was therefore far more likely to have been evaluated with no measure of the wearer's experience than with one (18 of 19 versus 1 of 19), and 14 of the 19 individualized to the wearer's signal without engaging the wearer in any form. Level C shows the same pattern more quietly, with 8 of 9 transfer-learning studies in Modeled and none in Engaged, and Level B with 5 of 5.

Second, the cells at Levels E and F are filled by construction: all 3 Level E and all 10 Level F studies are Engaged because those mechanisms satisfy the Engaged definition (Section 2.6). The informative observation about Level F is not its tier but its composition: it constitutes the largest branch of the Engaged tier (10 of 19), it is built almost entirely without learned models (9 of 10), and it is built almost entirely on non-worn systems (8 of 10).

Third, work that combines an adaptive mechanism with any form of engagement is rare, and the two kinds of engagement should not be pooled. Of the 19 Level D studies, 3 are Engaged: Lee et al. (2024), who measured a preference rating alongside metabolic cost on 26 unimpaired wearers; Gui et al. (2017), who gave users continuous authority over walking speed and tested with two stroke patients but measured no subjective outcome; and Xiong et al. (2026), coded Engaged on designed-in user authority, with no subjective measure. The 3 Level E studies are Engaged by construction; their samples were one unimpaired participant (Chen, Ding and Zhang, 2023), three unimpaired participants plus one patient (Nathella et al., 2025) and seven unimpaired participants (Shafti et al., 2020), and in all three the objective function was a physiological or task-performance proxy (plantar pressure, task success rate, task score) rather than an elicited preference. Across the six Engaged studies at Levels D and E together, two recruited a patient and one measured a subjective outcome; the only other adaptive study with patients, Chen et al. (2025), tested six patients, measured no subjective outcome and sits in the Modeled tier.

**Table 4. User Involvement Tier by Personalization Level (86 studies; primary studies in parentheses).**

| Tier | A Mechanical | B Static | C Transfer | D Real-time / RL | E HIL optim.† | F Participatory† | N/A | Total |
|---|---|---|---|---|---|---|---|---|
| Ignored | 2 (2) | 0 | 1 (1) | 2 (2) | 0† | 0† | 23 (2) | 28 (7) |
| Modeled | 0 | 5 (5) | 8 (8) | 14 (14) | 0† | 0† | 12 (1) | 39 (28) |
| Engaged | 0 | 0 | 0 | 3 (3) | 3 (3) | 10 (10) | 3 (1) | 19 (17) |
| Total | 2 (2) | 5 (5) | 9 (9) | 19 (19) | 3 (3) | 10 (10) | 38 (4) | 86 (52) |

Note. † Levels E and F satisfy the Engaged definition, so these cells are determined by construction (Section 2.6). Every study with a mechanism at Levels A to F is a primary assistive or rehabilitative study; the two sets differ only in the N/A column.

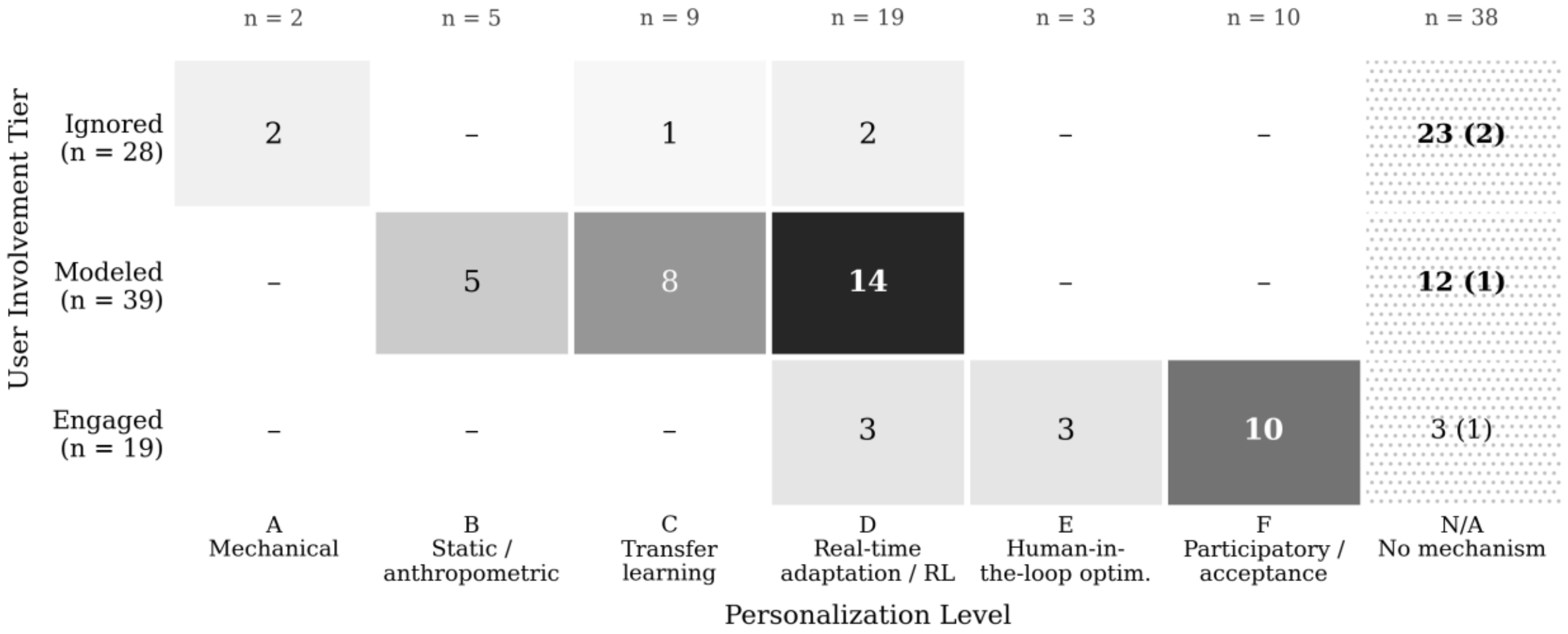

**Figure 3. Heat map of the cross-tabulation of User Involvement Tier by Personalization Level for the 86 included studies. Cell shading is scaled over the mechanism-bearing cells (Levels A to F); the N/A column is shown with a dotted fill, with the number of primary studies in parentheses. Column totals are given above each column.**

Supplementary Table S10 extends the cross-tabulation to validated population. Of the 19 Level D studies, 14 were validated on unimpaired participants only and 3 on no humans at all; two included patients alongside unimpaired participants and none was validated on target-population participants exclusively. Of the 10 Level F studies, 4 were validated on the target population alone and a further 3 on patients in a mixed or single-case design.

## 3.9 Sophistication, embodiment, involvement and validation

Table 5 reports the two planned associations on the 52 primary studies and the post hoc analyses that qualify them. Studies using an advanced AI method ($n = 25$) were compared with those using classical machine learning, bio-inspired control, no learned model, or a qualitative design with no model ($n = 27$). Three of the 25 advanced-method studies (12.0%) recruited any target-population participant, compared with 12 of 27 non-advanced studies (44.4%): risk ratio 0.27 (95% CI 0.09 to 0.85), $p = 0.014$. Five of 25 advanced-method studies (20.0%) were Engaged, against 12 of 27 (44.4%): risk ratio 0.45 (0.18 to 1.10), $p = 0.080$. Eight of the 25 advanced-method studies never involved a human participant at all, against 2 of 27. Excluding the qualitative study with no device (Arntzen et al., 2015) from the non-advanced arm leaves these estimates essentially unchanged (Engaged 11 of 26, risk ratio 0.47, 0.19 to 1.17; any patient 11 of 26, risk ratio 0.28, 0.09 to 0.90).

A post hoc analysis of embodiment shows a stronger division. Only 7 of the 32 worn-device studies (21.9%) reached the Engaged tier, against 9 of the 12 non-worn physical-system studies (75.0%): risk ratio 0.29 (0.14 to 0.61), $p = 0.003$. The same split appears in validation: 6 of 32 worn-device studies (18.8%) recruited any target-population participant, against 7 of 12 non-worn studies (58.3%): risk ratio 0.32 (0.14 to 0.76), $p = 0.023$. Studies with no physical system reached Engaged in 1 of 8 cases, the qualitative study.

Embodiment and method family are not independent, and the sophistication associations are confounded by embodiment. Within the 32 worn-device studies, 2 of 14 advanced-method studies (14.3%) and 4 of 18 non-advanced studies (22.2%) recruited any patient (risk ratio 0.64, 0.14 to 3.02; $p = 0.67$), and 3 of 14 versus 4 of 18 were Engaged (risk ratio 0.96, 0.26 to 3.62; $p = 1.00$). The point estimate for validation is in the same direction as the corpus-level result and the estimate for involvement is null, but the intervals are wide: with 14 and 18 studies the stratum cannot detect anything short of a large difference, so the within-stratum result is a failure to detect, not a demonstration of absence. The corpus-level association is produced largely by the other two strata. Of the 12 non-worn physical systems, the 4 advanced-method studies recruited no patients and 2 were Engaged, whereas the 8 non-advanced studies recruited patients in 7 cases and were Engaged in 7: a within-stratum difference in the same direction as the corpus-level result, on twelve studies, which the data cannot attribute to the method or to the sub-genre because genre was not coded. Of the 8 studies with no physical system, the 7 advanced-method studies were all deep-learning models evaluated without a device, none Engaged and one using recorded patient data, and the eighth is the qualitative interview study. What the stratified analysis establishes is that the corpus-level sophistication associations are confounded by embodiment, which is the measured proxy for research genre; within worn devices no difference was detectable, and within non-worn systems the data are consistent with either a within-genre difference or sub-genre confounding.

The reliability sample gave substantial agreement on tier ($\kappa = 0.73$, bootstrap 95% CI 0.40 to 1.00; 14 of 17 agreements) and moderate agreement on level ($\kappa = 0.57$, 0.27 to 0.84; 12 of 17), on the conventional scale (Landis & Koch, 1977; McHugh, 2012), between the primary coder and the language-model second coder described in Section 2.8. The sensitivity analysis described in Section 2.8 does not change the conclusions above. Substituting the second coder's tier assignments for the three sampled studies on which the model and the primary coder disagreed moves one study from Engaged to Modeled and two from Modeled to Ignored; the embodiment association remains (6 of 32 versus 9 of 12 Engaged; $p = 0.001$), the sophistication association on Engaged tier weakens (risk ratio 0.49, 0.20 to 1.22; $p = 0.138$), and the primary-study temporal contrast reported in Section 3.10 strengthens (5 of 27 versus 11 of 25; risk ratio 0.42, 0.17 to 1.04; $p = 0.071$). Supplementary Table S14 reports the same quantities under two further alternative codings: treating the three Level E studies as Modeled, and excluding the qualitative study with no device. The planned sophistication contrast is sensitive to the first of these, because the three human-in-the-loop optimizers are classed as advanced AI: with Level E treated as Modeled the risk ratio for Engaged tier falls to 0.18 (0.04 to 0.73).

**Table 5. Associations between AI method sophistication, device embodiment, user involvement and validation (52 primary assistive and rehabilitative studies).**

| Comparison | n | Engaged tier, n (%) | Any target-population participant, n (%) | No human validation, n (%) |
| --- | --- | --- | --- | --- |
| **Planned: AI method sophistication** | | | | |
| Advanced AI | 25 | 5 (20.0) | 3 (12.0) | 8 (32.0) |
| Non-advanced | 27 | 12 (44.4) | 12 (44.4) | 2 (7.4) |
| Risk ratio (95% CI); Fisher p | | 0.45 (0.18–1.10); 0.080 | 0.27 (0.09–0.85); 0.014 | |
| **Post hoc: device embodiment** | | | | |
| Worn on the body | 32 | 7 (21.9) | 6 (18.8) | 5 (15.6) |
| Non-worn physical system | 12 | 9 (75.0) | 7 (58.3) | 2 (16.7) |
| No physical system | 8 | 1 (12.5) | 2 (25.0) | 3 (37.5) |
| Risk ratio worn vs non-worn (95% CI); Fisher p | | 0.29 (0.14–0.61); 0.003 | 0.32 (0.14–0.76); 0.023 | |
| **Post hoc: sophistication within worn devices** | | | | |
| Advanced AI | 14 | 3 (21.4) | 2 (14.3) | 4 (28.6) |
| Non-advanced | 18 | 4 (22.2) | 4 (22.2) | 1 (5.6) |
| Risk ratio (95% CI); Fisher p | | 0.96 (0.26–3.62); 1.00 | 0.64 (0.14–3.02); 0.67 | |
| **Post hoc: sophistication within non-worn physical systems** | | | | |
| Advanced AI | 4 | 2 (50.0) | 0 (0.0) | 1 (25.0) |
| Non-advanced | 8 | 7 (87.5) | 7 (87.5) | 1 (12.5) |
| **Post hoc: sophistication within studies with no physical system** | | | | |
| Advanced AI | 7 | 0 (0.0) | 1 (14.3) | 3 (42.9) |
| Non-advanced | 1 | 1 (100) | 1 (100) | 0 (0.0) |

Note. Advanced AI = deep supervised learning, deep reinforcement learning, generative models, black-box optimization. Non-advanced = classical machine learning, bio-inspired neural control, rule- or model-based control with no learned component, and two qualitative studies with no model. Percentages are within row. Risk ratios compare the first row of each block with the second; no ratio is reported for the two smallest strata.

## 3.10 Temporal trends

Output volume has grown sharply: 9 studies to 2014, 9 in 2015 to 2019, 18 in 2020 to 2022 and 50 in 2023 to June 2026 (Figure 2c). Growth has not been matched by growth in user involvement (Table 6; Figure 4a). The Engaged share of the whole corpus was 3 of 9, 3 of 9 and 6 of 18 in the three earlier periods and 7 of 50 (14.0%) in 2023 to 2026: risk ratio for the recent period against all earlier work 0.42 (0.18 to 0.96), $p = 0.039$. That full-corpus contrast partly reflects the growth of secondary literature, which cannot be Engaged and which rose from 6 of 36 earlier studies to 18 of 50 recent ones; restricted to the 62 non-secondary studies the risk ratio is 0.51 (0.22 to 1.21), $p = 0.157$. Within the 52 primary studies, the set on which the paper's other associations are made, the Engaged share fell from 11 of 25 (44.0%) to 6 of 27 (22.2%): risk ratio 0.51 (0.22 to 1.16), $p = 0.140$. Target-population validation fell from 10 of 25 (40.0%) to 5 of 27 (18.5%): risk ratio 0.46 (0.18 to 1.17), $p = 0.127$. Confidence intervals on all three restricted contrasts include 1.

In absolute terms the corpus grew by 32 studies between the 2020 to 2022 and 2023 to 2026 periods, and the number of Engaged studies grew by one. Of the 27 primary studies published in 2023 to 2026, 16 were validated on unimpaired participants only and 6 on no human participants at all, so 22 (81.5%) contain no data from anyone in the population the technology is intended to serve.

Part of the decline among primary studies is compositional (Table 6; Figure 4b). Non-worn physical systems, the embodiment stratum with the highest Engaged share, fell from 9 of 25 earlier primary studies to 3 of 27 recent ones, while studies with no physical system rose from 2 to 6 and worn devices from 14 to 18; the advanced-AI share of primary studies doubled, from 8 of 25 (32.0%) to 17 of 27 (63.0%). The Engaged share within strata moved in different directions on very small numbers: within worn devices it rose from 2 of 14 (14.3%) to 5 of 18 (27.8%), within non-worn systems it fell from 8 of 9 to 1 of 3, and within studies with no physical system from 1 of 2 to 0 of 6. Direct standardization bounds the compositional contribution: had the recent period kept the earlier embodiment composition, its Engaged share would have been 27.6% rather than 22.2%; had the earlier period had the recent composition, its share would have been 30.5% rather than 44.0%. The shift in embodiment therefore accounts for roughly a quarter to three fifths of the 22-point fall, depending on the direction of standardization, and the remainder is a fall in engagement within the non-worn and algorithm-only strata that the small counts cannot estimate precisely.

**Table 6. User involvement and validation over time, with the embodiment composition of the primary studies in each period.**

| Period | Studies (all) | Engaged, n (%) | Primary studies | Engaged among primary, n (%) | Any target-population participant, n (%) | Worn: Engaged / n | Non-worn: Engaged / n | No physical system: Engaged / n |
|---|---|---|---|---|---|---|---|---|
| 2003–2014 | 9 | 3 (33.3) | 6 | 3 (50.0) | 3 (50.0) | 0 / 2 | 3 / 4 | 0 / 0 |
| 2015–2019 | 9 | 3 (33.3) | 8 | 3 (37.5) | 3 (37.5) | 1 / 6 | 1 / 1 | 1 / 1 |
| 2020–2022 | 18 | 6 (33.3) | 11 | 5 (45.5) | 4 (36.4) | 1 / 6 | 4 / 4 | 0 / 1 |
| 2023–2026 | 50 | 7 (14.0) | 27 | 6 (22.2) | 5 (18.5) | 5 / 18 | 1 / 3 | 0 / 6 |
| Total | 86 | 19 (22.1) | 52 | 17 (32.7) | 15 (28.8) | 7 / 32 | 9 / 12 | 1 / 8 |

Note. 2026 covers January to June only. Period boundaries were chosen to give comparable counts in the three earlier periods; the statistical contrasts in the text compare 2023–2026 with all earlier work.

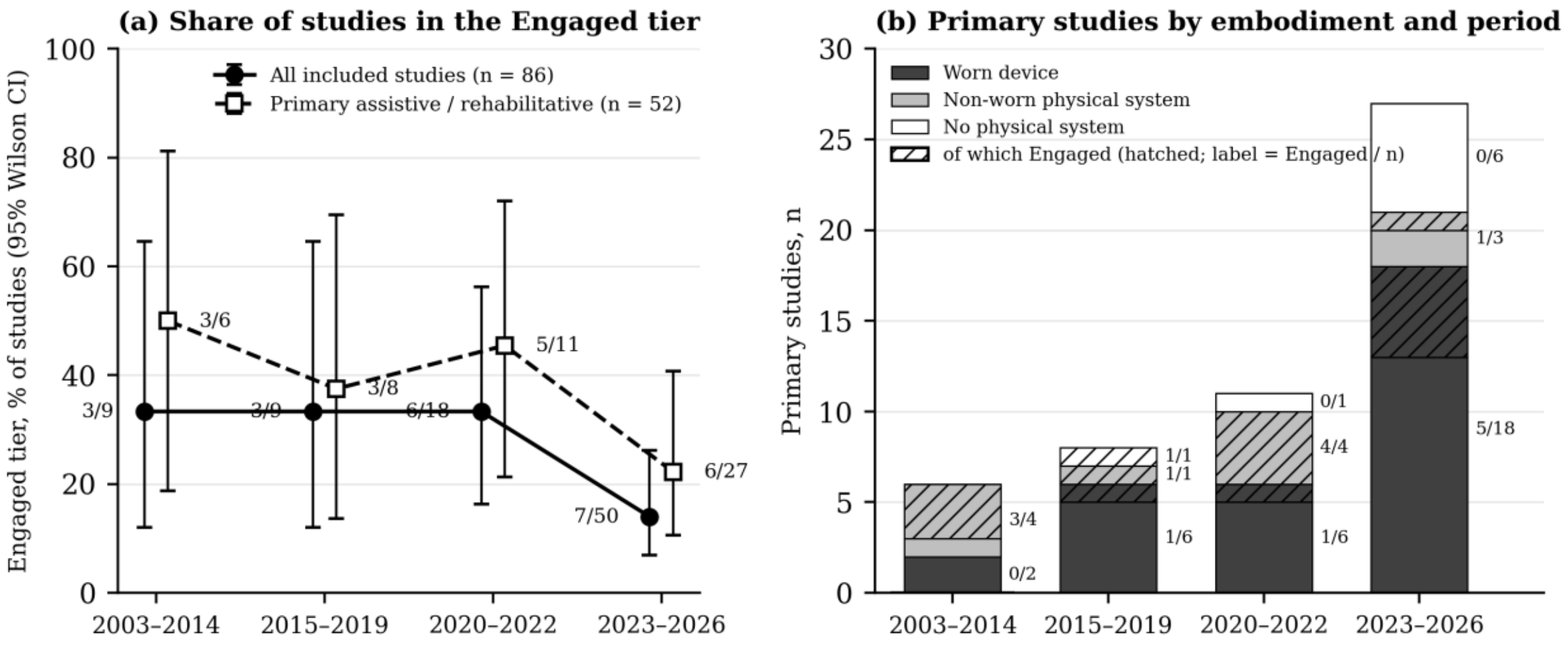

**Figure 4. User involvement over time. (a) Share of studies in the Engaged tier by publication period, for all included studies and for the 52 primary assistive and rehabilitative studies, with 95% Wilson confidence intervals; labels give counts. (b) Composition of the primary studies in each period by device embodiment; hatched segments and labels give the number of Engaged studies in each stratum.**

# 4. Discussion

## 4.1 Principal findings

This review set out to measure something the field has only asserted: the distance between personalizing a device to a person's signal and personalizing it to the person. Coding 86 studies on two axes shows that distance to be large and structured. Five results carry the argument. First, of the 19 real-time adaptive controllers in the corpus, 14 were evaluated without any measure of the wearer's experience, 2 never left simulation and 3 engaged the wearer in some form; only one of those three measured a subjective outcome, and it did so with unimpaired wearers. Second, only 9 of 86 studies measured anyone's subjective experience, 5 of them a patient's, and no study of a worn device asked a patient anything. Third, only 10 of 52 primary studies evaluated a system on two or more people from the population it is for, and no worn, actuated device in the corpus was tested on more than six. Fourth, advanced-method studies recruited patients at a quarter the rate of simpler systems, but the association is confounded by embodiment: the studies that ask and the studies that adapt are largely different studies in different genres, and within worn devices the contrast is not detectable. Fifth, the Engaged share of primary studies halved between the earlier periods and 2023 to 2026, on wide confidence intervals; roughly a quarter to three fifths of that fall is a shift in what is published, from non-worn systems to worn devices and offline algorithms, and the remainder is a fall within the non-worn and algorithm-only strata that the small counts cannot pin down. The sections that follow interpret each result, concede where the framework's own construction contributes to it, and set out what should change.

## 4.2 The field personalizes to signal, not to experience

The central result is the Level D row of Table 4. Nineteen studies implement real-time adaptation, the mechanism the field regards as the frontier of personalization, and in fourteen of them the only evidence that the adaptation served the wearer is that a kinematic or physiological signal tracked a target more closely. Those fourteen are not weak studies. They include a six-degree-of-freedom cable-driven upper-limb exoskeleton with diffusion-model intention prediction evaluated in a two-week trial with six patients (Chen et al., 2025), a modular neural controller that synchronizes to each wearer's gait on a commercial exoskeleton (Srisuchinnawong et al., 2024), and a reinforcement-learning scheme that learns assistive strategies from physical interaction (Hamaya et al., 2017). What they share is an outcome vocabulary in which the person appears as tracking error, interaction torque or metabolic rate, and never as a respondent.

This is what we mean by personalization to signal. It is a real capability, and it is not the same claim as personalization to experience; the corpus shows how completely the first has stood in for the second. Five studies in the corpus carry the words personalized or individualized in their title; all five are in the Modeled tier (Chen et al., 2025; Zhao et al., 2025; Ren et al., 2025; Romero-Sorozabal et al., 2024; Akkawutvanich & Manoonpong, 2023), and none asked a participant anything. The two-axis coding makes the substitution countable: 48 studies describe a personalization mechanism, 19 measure or empower the person, and the overlap is 16 studies, of which 10 are acceptance and participatory studies whose mechanism is the person's judgement itself.

The asymmetry is sharpest where it matters most. Level E, human-in-the-loop optimization, is the point at which the field comes closest to optimizing against the wearer, because the optimizer's objective is a quantity measured on that wearer; that is why the framework places it in the Engaged tier. But in all three

Level E studies the objective is a proxy: plantar pressure (Chen, Ding and Zhang, 2023), success rate against a motor-learning challenge point (Nathella et al., 2025), and task score in a collaborative game (Shafti et al., 2020). None optimizes against an elicited preference, and none asks afterwards whether the optimum felt better. By the review's own distinction these studies personalize to signal with the person's response as the signal, and we report them as Engaged by construction rather than by evidence. The distinction matters because a study that compared preference-based and physiological tuning found them to diverge: wearers' preferred exoskeleton settings were unrelated to the anthropometric variables used to initialize them, and experienced users preferred far more assistance than novices (Ingraham et al., 2022). A field that optimizes metabolic cost and reports it as personalization has made a defensible engineering choice and an unexamined claim about the person.

There are, within the corpus, demonstrations that the two senses can be combined at low cost. Lee et al. (2024) measured metabolic cost and a 0 to 10 preference rating on the same community walking route and found the AI-controlled condition preferred as well as more efficient; the preference measure added one question to an otherwise conventional protocol. Trinh et al. (2020) reported a System Usability Scale score alongside gait corrections in a four-week clinical deployment, and Otálora et al. (2023) administered a shortened Quebec User Evaluation of Satisfaction with assistive Technology alongside electromyography. What is absent is the expectation that one asks, and the corpus shows it to be absent most completely where the device is worn: of 32 worn-device studies, three asked an unimpaired wearer and none asked a patient. Qualitative work in and around the corpus suggests what such questions would surface. Sørensen et al. (2025) found that wheelchair users with spinal cord injury welcomed a home robot's help with household tasks and drew a firm line at intimate care, and Arntzen et al. (2015) describe long-term recovery after stroke as a negotiation between body, participation and self in which a device's value is inseparable from how it is experienced. Neither preference structure would have been surfaced by any kinematic metric.

## 4.3 Sophistication and engagement are decoupled, and why

The corpus-level finding that advanced-method studies recruit patients at one quarter the rate of simpler systems invites an interpretation the stratified analysis does not support: that sophistication displaces the person, as if effort spent on the model were taken from effort spent on the patient. Within worn devices the two groups recruit patients and reach the Engaged tier at similar low rates, on numbers too small to exclude a moderate difference. The corpus-level association arises instead because advanced methods are concentrated in two genres, exoskeleton control and offline algorithm development, whose research traditions do not recruit patients, while the genres that do recruit patients, socially assistive robotics and clinical gait-trainer research, seldom use learned models. In the non-worn stratum, on twelve studies, the data cannot separate the method from the sub-genre (Section 3.9). What the stratified analysis does establish is that the corpus-level sophistication effect is confounded by embodiment, which is our measured proxy for research genre.

The decoupling is therefore a property of how the field is organized rather than of any individual study's priorities. We have not coded venue discipline, so the following is a hypothesis consistent with the embodiment result rather than a tested claim: the communities that build adaptive controllers publish where the evaluable claim is tracking performance on a small sample of healthy adults, and the communities that measure acceptance publish where the evaluable claim is the response of the people the system is for. Each produces the evidence its own venue rewards, and the result is a literature in which the capability to adapt and the practice of asking are both present but almost never co-located.

This reading cannot be fixed by a single study doing both. It implies that the controller optimized against metabolic cost will continue to be evaluated on seven healthy adults, and the acceptance survey run with eleven patients (Raigoso et al., 2021) will continue to concern a robot whose behaviour is scripted, unless something changes in what each community is asked to report. The advanced-AI share of primary studies doubled between the two most recent periods, from 32% to 63%, so the genre in which the person is absent is the genre that is growing. Deep reinforcement learning is the extreme case: of nine such studies in the corpus, six never leave simulation and a seventh reaches only bench validation, so for the method the field most often cites as the future of adaptive assistance, the body in the loop is almost always a musculoskeletal model (Luo & Sun, 2021; Silvino et al., 2025).

## 4.4 Why embodiment stratifies involvement

The strongest association in the corpus is a post hoc one. Worn devices reach the Engaged tier in 22% of primary studies; non-worn physical systems reach it in 75%. The same split appears in patient recruitment, and it is the division that produces the corpus-level sophistication effect. We advance an interpretation in three parts, all concerning the conditions under which studies are produced rather than the devices themselves.

The first is disciplinary provenance. Socially assistive robotics descends from human–robot interaction, a field whose foundational instruments are acceptance models (Heerink et al., 2010; Venkatesh et al., 2003) and whose primary outcome is, by definition, how the person responds. Grounded gait trainers descend from clinical rehabilitation engineering, where the device is a therapy delivery system and the therapist and patient are already present in every session; the biofeedback work of Riener et al. (2006) and Lünenburger et al. (2007) involved patients because the clinic supplied them. Worn exoskeletons descend from mechatronics and biomechanics, where the device is the object of study and the wearer is the plant. In each case the study measures what its parent discipline counts as the result.

The second is what the outcome is. For a socially assistive robot, acceptance is not an additional measurement; it is the effect the system exists to produce, so a study without it has no result. For a worn exoskeleton the effect the system exists to produce is torque delivered at the right moment, and a study can report a complete result without any human judgement at all. Comfort, trust and tolerability, the quantities that determine whether a worn device is used, are precisely the ones that are not the controller's output, and so they fall outside what the study is designed to show.

The third is the cost and risk of putting an actuated device on an impaired body. Recruiting a patient for an acceptance interview about a home robot requires ethics approval and an accessible room; recruiting a patient to wear a powered knee exoskeleton requires a safety case, a clinical partner and a device built to the standard that case demands. The safety-assessment literature identifies multi-directional excessive forces on soft tissue and joints as the principal hazard of these devices and notes that validated limit values and measurement methods are still lacking (Bessler et al., 2021). Under those conditions a laboratory emulator and seven healthy adults are not a lapse; they are the responsible first step. The problem the corpus documents is that it contains almost no second steps. No worn, actuated device in 86 studies has been evaluated on more than six patients, and the three worn-device studies with the largest patient samples are a two-week clinical trial with six (Chen et al., 2025), a case series of three (Huang et al., 2023) and a brain–computer-interface study with two (Gui et al., 2017).

## 4.5 The decline in engagement, 2023 to 2026

The fall in the Engaged share is the finding most likely to be quoted and the one that most needs qualification. The full-corpus contrast (33% to 14%) is the one that reaches conventional significance, and it is also the least informative, because it is inflated by the growth of review literature that cannot engage a user. The contrast that matters is on the 52 primary studies, where the share fell from 44% to 22% with a confidence interval that includes no change.

The decomposition in Section 3.10 says something more specific than either headline. Part of the decline is compositional. The vocabulary of embodied intelligence has drawn a large volume of new work into the same bibliographic space, and that work is disproportionately secondary, disproportionately out of domain and, where primary, disproportionately algorithmic; within primary studies, non-worn physical systems fell from 9 of 25 to 3 of 27 while algorithm-only studies tripled. Standardizing the recent period to the earlier embodiment composition, or the earlier period to the recent composition, attributes roughly a quarter to three fifths of the fall to that shift. The remainder is not a shift in composition but a fall within strata, and here the picture is mixed on very small numbers: within worn devices the Engaged share rose, from 2 of 14 to 5 of 18, while within non-worn systems it fell from 8 of 9 to 1 of 3 and within algorithm-only studies from 1 of 2 to 0 of 6. The decline is therefore partly a change in what is published and partly a change within the non-worn and algorithmic genres; it is not a decline within exoskeleton research, which on these numbers moved the other way.

One residual trend survives the decomposition and should be stated plainly. Among primary studies, target-population validation fell from 40% to 19% across the same interval and the advanced-AI share doubled. Neither contrast is significant on these numbers, but the direction is consistent with a literature increasingly built on healthy-adult data in service of methods that have not yet reached a patient. Whether that is a transient feature of a field in a methods phase or a durable feature of its incentives cannot be decided from a cross-section, and we return to it as a question for future work.

## 4.6 What the two axes add over existing reviews, and where they do not

The reviews summarized in Section 1.4 organize the literature by sensing, control architecture, device class or clinical population. Each is useful for its purpose and none can see the pattern reported here, because the pattern lives in the joint distribution of two properties no technology-centred review codes: whether the person was asked, and by what mechanism the device adapts. The benchmarking literature has argued that wearable-robot evaluation needs a user-experience perspective alongside function and methodology (Torricelli et al., 2020); the present review supplies the measurement that argument lacked, by showing how far the user-experience perspective is from being standard practice and in which parts of the field it is absent.

The framework's limits were set out in Section 2.6 and bear repeating in the light of the results. The axes are partially nested: the thirteen studies at Levels E and F are Engaged by definition, so the upper-right cells of Table 4 (Ignored or Modeled at E or F) are empty by construction, and the Engaged tier's size is partly a product of where the definitions draw the line. We do not rest the argument for the informative region there. We rest it on Level D, where the definitions are silent about the person and the data speak: the 19 real-time adaptive controllers split 2, 14 and 3 across Ignored, Modeled and Engaged. Levels B and C tell the same story with fewer studies, 5 of 5 and 8 of 9 in Modeled, and none in Engaged. A reader who prefers to treat human-in-the-loop optimization against a proxy as Modeled, which the review's own distinction would support, may move the three Level E studies. Supplementary Table S14 reports the consequences: the Engaged tier falls to 16 studies, the count of studies that measured anyone's experience stays at 9, the Level D row is untouched, the embodiment contrast strengthens slightly, and the sophistication contrast on Engaged tier strengthens, because all three Level E studies use methods classed here as advanced AI (two black-box optimizers and one reinforcement-learning controller), so moving them removes three of the five advanced-method Engaged studies and none of the non-advanced ones.

A second limit is the Engaged tier itself. It pools four different things: subjective measurement, with instruments ranging from a validated questionnaire to a single ad hoc rating; user or therapist authority without measurement; optimization against the person's response; and conceptual work that centres the person. The sub-coding in Section 3.6 shows that fewer than half of Engaged studies measured anyone's experience and that one validated questionnaire would move a Modeled study across the line. Engaged is therefore a minimal criterion. It identifies the studies in which the person appears as anything other than a signal; it does not certify user-centred evaluation, and the paper does not use it to. The reproducibility of the categories, assessed against a language-model second coder working from the charted text (Section 2.8), is substantial for tier and moderate for level: $\kappa$ was 0.73 and 0.57 on 17 studies, with intervals wide enough that the true agreement could be fair or near perfect, and the disagreements fell on the boundaries we had identified in advance, between Ignored and Modeled for offline work on recorded participants and between Modeled and Engaged for designed-in authority. The framework is reliable enough to support the aggregate pattern, which does not change under the second coder's assignments, and not reliable enough to adjudicate individual studies without discussion.

## 4.7 Implications for design and evaluation

The findings translate into four proposals, each addressed to the point in a study's life at which the person currently disappears.

First, the claim of personalization should name its sense. A study whose contribution is that a controller tracks the wearer's gait should say that it personalizes to a signal, and a study that has elicited comfort, trust, preference or acceptance should say that it personalizes to experience. Both claims are legitimate; conflating them is not. The two-axis coding in this review is one way to make the distinction operational, and authors can position their own study on it in a sentence.

Second, the objective of adaptation should include the person where the person can be measured. Human-in-the-loop optimization has shown that a wearer's physiological response can drive an optimizer to settings that outperform generic tuning (Zhang et al., 2017; Slade et al., 2022); preference-based tuning has shown that wearers can also drive the optimizer directly and that the result differs from physiological optima (Ingraham et al., 2022). The next generation of Level E studies should optimize against a preference or comfort judgement at least once, if only to report how far it lies from the metabolic optimum. Until that has been done the field cannot say whether the two senses of personalization agree.

Third, the instruments exist and should be used. Device satisfaction can be measured with the Quebec User Evaluation of Satisfaction with assistive Technology (Demers et al., 2002), usability with the System Usability Scale (Brooke, 1996), and acceptance of socially assistive systems with the Almere model (Heerink et al., 2010); the corpus already contains an example of each (Otálora et al., 2023; Trinh et al., 2020; Raigoso et al., 2021). Their absence from exoskeleton studies is not for want of instruments. A validated questionnaire administered after the last trial would move most Modeled worn-device studies into the Engaged tier at small cost, and would begin to supply the comparative evidence on comfort and trust that developers say they want and do not collect with validated measures (Ármannsdóttir et al., 2020). The obvious objection is that this makes the tier easy to satisfy, and that is precisely the point: the criterion is easy to satisfy and most worn-device studies do not satisfy it.

Fourth, the population on which a system is validated should be reported as a result, not as a limitation. The distinction between unimpaired-only, single-case, mixed and target-population validation used here could be adopted directly; a study that reports a 95% gait-phase accuracy on ten healthy adults and intends the device for people after stroke has reported a result on one population and a hypothesis about another. Involving users early is known to improve designs and is known to be constrained by time and money (Shah & Robinson, 2007); what this review adds is that the constraint binds hardest exactly where comfort and trust matter most, on devices worn on an impaired body, and that the first patient study, when it comes, typically involves one to six people.

## 4.8 Implications for reporting standards

Reporting guidance for studies of assistive and rehabilitative Physical AI should require three disclosures that are currently optional and, in most of the corpus, absent. The first is the sense of personalization claimed, as above. The second is the user-involvement status of the study: whether a signal from an identifiable participant individualized the system, whether any subjective outcome was measured, from whom and with what instrument, and whether the user or a clinician held authority over the system's behaviour. The third is the validated population, stated in the abstract: the number of unimpaired and target-population participants on whom each reported result was obtained.

These are low-cost disclosures. They do not require a study to engage users; they require it to say whether it did, so that the field can count. The reviews in this corpus call for user-centred design almost without exception and specify no mechanism for achieving it; a reporting requirement is a mechanism. The benchmarking frameworks now being developed for wearable robots already propose user-experience measures as a core perspective (Torricelli et al., 2020), and the three disclosures above would let a future review measure whether that proposal has changed practice, rather than, as here, measuring the distance from a standard that did not yet exist.

# 5. Limitations and future work

## 5.1 Limitations of the review

The review's limitations are stated here together, in the order in which a reader would meet them.

Screening was prioritized, not exhaustive, and this is the principal limitation. Of 1,088 unique records, 110 were assessed and 978 were ranked but never individually screened. The stopping point was set on resource grounds, the inclusion rate among screened records was between 60% and 100% in every decile to rank 100 and 40% in the last ten ranks, and the random-sample check reported in Section 3.1 estimates that roughly 85 further eligible assistive or rehabilitative studies (interval 50 to 140; up to about 110 if the undecidable records that could be in English are eligible) lie below it, together with roughly 460 records that would enter the contrast set. The corpus is therefore a relevance-ranked sample of the literature retrieved by the search, and the prevalence estimates in this paper are estimates on that sample. Three consequences follow. The absolute counts (19 Engaged studies, 15 studies with patients) are lower bounds for the literature, not totals. The proportions are subject to selection by relevance to the query: because the ranking rewards lexical overlap with the topic statement, records whose abstracts share its vocabulary of assistance, rehabilitation, patients and users are expected to rank higher, so the Engaged share and the patient-recruitment rate reported here are more likely to overstate than to understate the shares in the full set, and the central gap is if anything larger than reported. The temporal contrasts are the most exposed, because recent abstracts that adopt embodied-intelligence vocabulary may rank differently from older ones for reasons unrelated to user involvement. The prioritization precedents cited in Section 2.4 are iterative procedures that stop on a run of irrelevant records; a static ranking screened to a fixed depth is a weaker design, and we describe it as such. Full screening of the sampled eligible records, or of the whole tail, is the first task for any extension of this work.

Four screened records could not be obtained in full text and are therefore absent from the corpus (Supplementary Table S3, ranks 2, 4, 8 and 107). On their abstracts, three would probably have been eligible: a review of artificial intelligence in therapeutic and assistive exoskeletons, a conference report of an upper-limb rehabilitation robot that adapts its assistance to physiological stress detected by deep reinforcement learning, and a 2026 journal article reporting a hip exoskeleton with learned gait-phase estimation evaluated on seven people with Parkinson's disease. The last would have been the largest worn-device patient sample in the corpus. Its abstract reports gait outcomes only, so it would have been coded Modeled, and its inclusion would raise worn-device patient recruitment from 6 of 32 to 7 of 33 primary studies and the largest worn-device patient sample from six to seven; it would add one Modeled, worn, target-population study to the relevant denominators without altering the direction of any contrast reported. Two full-text exclusions are borderline under the criteria as written: an offline classifier trained on logged data from robot-aided therapy (rank 23), excluded because no physical system or closed loop was studied, and a systematic review of embodied AI across healthcare (rank 109), excluded because it has no assistive or rehabilitative focus. The first would have entered the primary set as an offline algorithmic study in the Modeled tier and the second as a secondary record; neither changes the direction of any contrast reported.

The search followed a vocabulary rather than a technology. The strategy required a term from the family physical AI, embodied AI or embodied intelligence, which captures the literature that describes itself in those words and misses assistive and rehabilitative work that does not. Exoskeleton, orthosis and exosuit studies that never invoke embodiment framing are therefore under-represented, and the corpus should be read as the field as it presents itself under the Physical AI label rather than as the whole of assistive robotics. Three databases were searched and grey literature was not; English-language restriction excluded at least one otherwise relevant report. The review was not prospectively registered, reasons for exclusion at full text were reconstructed retrospectively rather than logged, the number of references examined during citation chasing was not recorded, and the verbatim topic statement used for the relevance ranking was not preserved in the screening log; the ranked list with its scores is supplied and reproduces the screening order, but the ranking itself cannot be regenerated. One further consequence of the permissive concept criterion is visible in the contrast set, which admits general reviews of medical AI with no embodied system (for example Londhe & Bhasin, 2019); such records are never counted in primary analyses.

Screening, charting and primary coding were performed by one reviewer, with the charting read and commented on by a second author and with a language-model second coder on a 20% sample of the coding (Section 2.8). Agreement was substantial on tier and moderate on level, with wide intervals, and it measures the coding step conditional on the extraction. A language model is not an independent human coder. Its agreement with the primary coder shows that the definitions in Table 1 can be applied reproducibly to the charted text by a reader other than the primary coder; it does not show that two members of the field would agree, and the kappa values should be read with that distinction in mind. The same caveat applies to the recall check in Section 3.1, which is why the records it classed as eligible or undecidable are listed individually. The classification axes were constructed from the charted data and the associations in Section 3.9 were examined on the same data, so the review is exploratory throughout and the planned and post hoc analyses are labelled as such. Four primary-coder decisions are borderline and are disclosed with the team's reasoning. Guerra et al. (2024) was coded Ignored at Level C although transfer learning necessarily uses recorded human signals, because the study's object was user-independent generalization evaluated offline and no participant's signal individualized a system in the study; a reader who treats cross-subject evaluation as individualization would place it in Modeled. Gordon et al. (2018) was coded Ignored although an adaptive-oscillator controller consumed live hip-angle data from seven participants, because the study's object was a performance-quantification method and the controller was not individualized by that data; a stricter reading would place it in Modeled. Beraldo et al. (2024) was coded Modeled although the closed human loop is explicitly future work, because a live pose stream from a demonstrator entered the pipeline; the second coder placed it in Ignored, and we regard either as defensible. Xiong et al. (2026) was coded Engaged on the basis of designed-in user authority rather than any measured subjective outcome; the second coder placed it in Modeled, and the sensitivity analysis shows the aggregate findings do not depend on it. The Engaged tier is a minimal and heterogeneous criterion, as discussed in Section 4.6, and Levels E and F overlap it by construction, so the informative-region argument rests on Levels B to D. Finally, the largest target-population sample in the corpus ($n = 45$; Riener et al., 2006) comes from an overview of an ongoing robot-aided gait programme that pools several evaluations, and should be read as programme-level rather than single-study evidence.

The statistical analysis is descriptive. With 52 primary studies and cell counts in single figures, the risk ratios have wide intervals and the Fisher tests index the strength of pattern in this corpus; they do not license inference to the field, no multiplicity adjustment was made, and the within-stratum analyses were post hoc and underpowered. The temporal contrasts compare periods of very different size and composition and the most recent period is a half year short.

### 5.2 Future work

Three lines of work follow from the gaps documented, and each is stated as a claim the corpus supports rather than as a general exhortation.

First, studies that combine an adaptive mechanism with measured engagement barely exist. Six of 86 studies pair a Level D or E mechanism with any form of user involvement; two of those six included a patient and one measured a subjective outcome. The experiment the field needs is not exotic: a real-time or human-in-the-loop adaptive controller, evaluated on a target population of at least the size now routine in socially assistive robotics, with a validated comfort, trust or acceptance instrument administered alongside the kinematic and metabolic outcomes. Every component of that design exists somewhere in the corpus; they have not yet appeared together.

Second, no study in the corpus optimizes against wearer preference or comfort measured in real time. All three human-in-the-loop studies optimize a physiological or performance proxy. Preference-driven tuning has been demonstrated outside the corpus and found to diverge from anthropometric and physiological tuning (Ingraham et al., 2022). The open questions are whether the divergence persists in impaired populations, whether preferred settings are stable over days and weeks of use, and whether they predict continued use, which is the outcome abandonment research says matters (Phillips & Zhao, 1993). A longitudinal study that tracks preference, physiological cost and device use together in a small patient cohort would answer more than any further accuracy benchmark.

Third, reviews in this field routinely call for user-centred design without specifying a mechanism. Every secondary study in this corpus that addresses the question recommends it; none counts how far practice is from it or proposes what a study must report to close the gap. The two-axis framework and the three disclosures in Section 4.8 are offered as one such mechanism. Their test is empirical: a repeat of this review in five years, on the same vocabulary, with the tail screened, and on the same axes, would show whether the Modeled cell at Level D has shrunk, whether the Engaged tier has diversified beyond the acceptance genre, and whether worn devices have reached their second patient study.

## 6. Conclusion

Research on Physical AI for assistive and rehabilitative systems has developed a substantial capability to make a device react to a physiological or kinematic signal, has developed that capability disproportionately in the subfields that place machines in direct physical contact with users, and has not developed a corresponding practice of measuring what that reactivity is worth to the person experiencing it. In the 86 studies reviewed, 14 of 19 real-time adaptive controllers individualized to the wearer's signal without engaging the wearer in any form and only 1 measured a subjective outcome, 9 studies measured anyone's experience at all, and no worn device was evaluated by asking a patient. The capability and the practice are concentrated in different parts of the literature, and the field's recent growth, in the literature as a whole, has drawn in more of the former than the latter. Personalization, in this literature, is in most cases personalization without the person. The remedy is not a different algorithm. It is that studies say which sense of personalization they claim, on whom they showed it, and whether anyone was asked.

# Declarations

**Funding.** This research received no specific grant from any funding agency in the public, commercial or not-for-profit sectors.

**Conflicts of interest.** The authors declare no competing interests.

**Ethics approval and consent to participate.** Not applicable; the study is a secondary analysis of published literature.

**Consent for publication.** Not applicable.

**Data availability.** The coded dataset for all 86 studies, the charting sheet, the ranked screening list with similarity scores, the reliability sample with both coders' assignments, the recall-check sample with its screening decisions, and the analysis scripts that reproduce every count, table and figure in this article are supplied as supplementary material and will be deposited in a public repository with a persistent identifier on acceptance.

**Use of generative artificial intelligence.** A large language model (Claude Fable 5.1, Anthropic; October 2026) was used, under the authors' direction, for the blind second coding of the reliability sample and for the title-and-abstract screen of the recall sample, both described in Section 2.8 and both run in fresh sessions separate from any work on the manuscript, with the verbatim instructions and outputs supplied in the data deposit; for writing and checking the analysis scripts; and for language editing and structuring of the manuscript. All screening decisions on the included corpus, all charting and primary coding, and all interpretations are the authors' own. The authors reviewed every model output and take full responsibility for the content of the article.

**Registration and protocol.** The review was not prospectively registered and no protocol was published.